\documentclass[12pt]{article}
\usepackage[T1]{fontenc}
\usepackage[english]{babel}
\usepackage{amsmath,amssymb}
\usepackage{graphicx}
\usepackage{array}
\usepackage{booktabs}
\usepackage{longtable}
\usepackage{multirow}
\usepackage[table]{xcolor}
\usepackage{caption}
\usepackage{cite}
\usepackage[hidelinks]{hyperref}
\usepackage{geometry}
\usepackage[UTF8,scheme=plain,fontset=fandol]{ctex}
\usepackage{amsthm,mathrsfs,xspace}
\theoremstyle{plain}
\newtheorem{theorem}{Theorem}

\theoremstyle{definition}

\DeclareRobustCommand{\revision}[1]{#1}
\title{Generalization of Link Prediction Algorithms}
\author{Xinshan Jiao\textsuperscript{1,\ensuremath{\dagger}}, Zhenyu Deng\textsuperscript{1,\ensuremath{\dagger}}, Yuxin Luo\textsuperscript{2},\\
Yilin Bi\textsuperscript{1}, Tao Zhou\textsuperscript{1,*}\\[0.5em]
\small \textsuperscript{1}CompleX Lab, School of Computer Science and Engineering,\\
\small University of Electronic Science and Technology of China, Chengdu 610054, China\\[0.3em]
\small \textsuperscript{2}Department of Computer Science, University of Warwick,\\
\small Coventry CV4 7AL, United Kingdom}
\begin{document}
\maketitle
\begingroup
\renewcommand{\thefootnote}{\ensuremath{\dagger}}
\footnotetext{These authors contributed equally to this work.}
\renewcommand{\thefootnote}{*}
\footnotetext{Corresponding author: \href{mailto:zhutou@ustc.edu}{zhutou@ustc.edu}.}
\endgroup
\begin{abstract}
\revision{Link prediction aims to infer missing links from partially observed networks. Existing studies mainly focus on predictive performance, with relatively little attention paid to how well algorithms generalize from observed to unknown links. Here we measure generalization ability by the relative gap between the test performance obtained with hyperparameters selected on the validation set and the best test performance achievable across all candidate hyperparameters. Experiments with six heuristic algorithms and three learning-based algorithms on 75 real-world networks show that heuristic algorithms consistently exhibit smaller relative gaps, indicating stronger generalization ability. To understand this difference, we decompose the difference between empirical risk on the observed network and expected risk on the complete network into statistical error due to finite samples and topological error due to incomplete network structure. We derive an upper bound on this difference involving the complexity of the prediction function class and the algorithm's sensitivity to structural perturbations. Further experiments show that learning-based algorithms exhibit higher empirical complexity and greater sensitivity to structural perturbations. Our results suggest that higher predictive performance does not necessarily imply better generalization and that both aspects should be considered when evaluating link prediction algorithms.}
\end{abstract}

\section{Introduction}

Link prediction is a fundamental problem in network science that aims to \revision{infer missing or future links from observed network structure}. Over the past two decades, researchers have extensively studied theoretical models, algorithms, and applications of link prediction~\revision{\cite{David_2003,AlHasan_2006,Zhou_2009,Lu_2011,Menon_2011,Wang_2015,Perozzi_2014,Barabasi_2016,Martinez_2016,Grover_2016,Zhang_2018,Zhou_review_2021}}. In practice, link prediction has been used to infer relationships in social networks~\cite{David_2003,Hasan_2011,Backstrom_2011,Wang_2017,Wang_2021,Carchiolo_2022,Zhou_2025}, predict protein-protein interactions in biological networks~\cite{Cannistraci_2013,Istv_2019,Nasiri_2021}, model drug responses~\cite{Stanfield_2017}, and identify potential user interests in recommender systems~\cite{wenqi_2019,Vahidi_2021,Afoudi_2023,Zhou_2009}. As research has progressed, researchers have proposed numerous prediction methods based on network structure and representation learning and compared their predictive performance using various evaluation metrics. Existing studies typically compute features from the training set, select hyperparameters on the validation set, and evaluate predictive performance on the test set. \revision{Repeated random splits are widely used} to reduce the effects of randomness in data splitting. However, only the observed network and the validation data are available for hyperparameter selection. The hyperparameters that work best on the validation set may not work best for predicting unknown links. As a result, the test performance achieved with the selected hyperparameters may fall short of the best test performance achievable across all candidate hyperparameters. A larger gap indicates that the hyperparameters selected using the available information are less effective on unseen data, reflecting poorer generalization performance.

Previous studies have shown that the performance of link prediction algorithms depends on the type and size of the network, how the data are split, and the mechanisms responsible for missing links~\cite{Lichtenwalter_2010,Bi_domain_2026,Varma_2006,de_2020,JJ_2016,Meng_2020,Xu_predictability_2026,Jiao_split_2026}. Different algorithms may exhibit different degrees of performance degradation or improvement when the distributions of training and evaluation data change~\cite{Dong_2022,Jay_2025,zhu_2024,Aiyappa_bias_2025,Yilmaz_bias_2025}. Limited validation data can also affect the outcome of hyperparameter selection~\cite{Cawley_2010}. A distinctive feature of link prediction is that observed links serve two purposes. They provide the data for training and evaluation and form the network structure that algorithms use to compute prediction scores. Missing links therefore reduce the amount of available data and may alter the topology used for prediction, affecting both predictive performance and hyperparameter selection.

In link prediction, some simple heuristic algorithms have been shown to \revision{perform at least as well as complex machine learning algorithms~\revision{\cite{Mara_2020,Muscoloni_2023,Menand_2024}.}} Heuristic algorithms rely mainly on paths, neighborhood structure, or random walks to compute prediction scores, whereas learning-based algorithms predict links through learned node representations. Because the two classes of algorithms use network information differently, their predictions may also respond differently to changes in network structure and hyperparameters. We therefore ask whether different classes of link prediction algorithms can approach their best achievable performance across candidate hyperparameters when hyperparameter selection relies on limited network information.

Ideally, we could quantify the effect of missing network information by comparing how well an algorithm performs when the same network is fully observed and when it is only partially observed. In practice, real-world networks are rarely observed in full. This makes it difficult to establish a performance benchmark for the fully observed network or to determine directly how the observed network differs from the true network. We therefore focus on a question that can be answered experimentally. Given an observed network and a set of candidate hyperparameters, how much predictive performance is lost, relative to the best achievable performance, when hyperparameters are selected on the validation set? Common metrics such as AUC and AUPR measure predictive performance~\cite{Jiao_2024,Wan_2025,Inconsistency_2024}, but neither alone tells us how close the selected hyperparameters come to achieving the best performance among the candidates. For each algorithm, the benchmark is the highest test performance achieved across all candidate settings. The Loss Ratio measures the relative gap between this benchmark and the test performance obtained with the hyperparameters selected on the validation set. The benchmark is used only for post hoc evaluation and plays no role in hyperparameter selection. A comparison of six heuristic algorithms and three learning-based algorithms on 75 real-world networks shows a clear difference between the two classes. On every network, the mean Loss Ratio across the three learning-based algorithms exceeds that across the six heuristic algorithms.

To better understand this difference, we examine prediction risk on partially observed networks and investigate the statistical and topological errors that may arise when network information is limited\revision{. We then examine how factors such as the Rademacher complexity of the function class and the sensitivity of the prediction operator to structural perturbations enter the generalization bound.}\revision{ Together, the theoretical analysis and the experiments provide a basis for understanding the differences in Loss Ratio between the two classes of algorithms.}

\section{Empirical Analysis}

We use 75 real-world networks from six categories: 13 animal social networks, 12 biological networks, 12 information networks, 13 social networks, 12 technological networks, and 13 transportation networks. All networks are undirected and unweighted. Detailed network statistics, including the number of nodes and edges, average degree, and network density, are provided in Section~\ref{app:network_details} of Materials and Methods.

We compare nine link prediction algorithms: six heuristic algorithms and three learning-based algorithms. The heuristic algorithms include Local Path (LP)~\cite{Zhou_2009,Lu_2009}, Katz~\cite{Katz_1953}, Leicht--Holme--Newman II (LHN-II)~\cite{Leicht_2006}, Random Walk with Restart (RWR)~\cite{Tong_2006_RWR}, \revision{Local Random Walk (LRW)~\revision{\cite{Liu_2010}}}, and Superposed Random Walk (SRW)~\cite{Liu_2010}. These algorithms compute prediction scores for node pairs based on network paths or random walks. The learning-based algorithms include DeepWalk~\cite{Perozzi_2014}, a graph autoencoder with a GCN encoder~\cite{Kipf_2016_GAE}, and Variational Graph Normalized Auto-Encoder (VGNAE)~\cite{Ahn_2021}. DeepWalk learns node representations from random walk sequences, whereas the latter two methods obtain node representations through graph autoencoders. All three methods use the learned representations to compute prediction scores. \revision{Details} of these algorithms are provided in Section~\ref{app:algorithm_details} of Materials and Methods.

\subsection{Loss Ratio}
\label{subsec:lossratio_methods}

\revision{Let} $G=(\mathcal V,E)$ be an undirected and unweighted network, where $\mathcal V$ and $E$ denote the sets of nodes and edges, respectively. We divide $E$ into a training set $T$, a validation set $V$, and a test set $P$, such that $E=T\cup V\cup P$ and $T\cap V=T\cap P=V\cap P=\varnothing$. The sizes of the three sets are controlled by a single sampling ratio $\rho$. First, a fraction $\rho$ of the edges in $E$ is sampled to form the test set $P$. A fraction $\rho$ of the remaining edges is then sampled to form the validation set $V$, and the rest form the training set $T$. This procedure ensures that the validation and test sets do not overlap and that the size of the test set is independent of how the validation set is sampled. The resulting ratio of training, validation, and test edges is $|T|:|V|:|P|=(1-\rho)^2:\rho(1-\rho):\rho$. In the experiments, we use $\rho\in\{0.2,0.3,0.4,0.5\}$. As $\rho$ increases from $0.2$ to $0.5$, the proportion of training edges decreases from $0.64$ to $0.25$, while the proportion of validation edges increases from $0.16$ to $0.25$. This \revision{allows} us to examine predictive performance and hyperparameter selection under varying proportions of observed links.




For each value of $\rho$, we use seven sampling strategies to construct the validation set $V$ and the test set $P$: Random, DegSum, DegMult, Betweenness, Closeness, PageRank, and Cluster~\cite{Bi_sampling_2026}. Random samples edges uniformly, regardless of their properties. The other six strategies assign sampling weights based on node degree, edge betweenness, closeness centrality, PageRank, or clustering coefficients. At each step, a specified number of edges is sampled without replacement. Details of the sampling weights are provided in Section~\ref{app:sampling_details} of Materials and Methods. Since the complete network is unobservable, the underlying mechanism of missing links is generally unknown. Each sampling strategy represents only one possible missing-link scenario~\cite{He_missing_2024,Bi_sampling_2026}. We therefore consider all 49 combinations of sampling strategies for $V$ and $P$ to assess the robustness of our findings across sampling configurations and reduce dependence on any single sampling choice.

During validation, features are computed from the training network $A_v=A(T)$. Predictive performance is evaluated on the validation set $V$ for each candidate hyperparameter setting, and the best setting is selected. During testing, the training and validation sets are combined to form the network $A_t=A(T\cup V)$. Features are recomputed, and predictive performance with the selected hyperparameters is evaluated on the test set $P$.
For a given test split, $P$ and $A_t$ remain fixed while different sampling strategies are used to construct $V$. This allows us to examine the effect of validation set construction under identical test conditions. Predictive performance is evaluated using AUC and AUPR~\cite{Zhou_2023,Jiao_2024,Inconsistency_2024,Wan_2025}. AUC measures the probability that a true link receives a higher prediction score than an unconnected node pair, with ties counted as half. AUPR measures the average precision weighted by increments in recall. Both metrics are defined in Section~\ref{app:evaluation_metrics} of Materials and Methods.

Let $\Lambda$ denote the set of candidate hyperparameters for an algorithm, and let $M$ denote either AUC or AUPR. The hyperparameters selected on the validation set and those that yield the best test performance are given by
$
\widehat\lambda_v
=\arg\max_{\lambda\in\Lambda}M(\lambda;A_v,V)$ and 
$
\widehat\lambda_t
=\arg\max_{\lambda\in\Lambda}M(\lambda;A_t,P),
$
respectively. \revision{We} define the Loss Ratio as:
\begin{equation}
    \mathcal L=\frac{M(\widehat\lambda_t;A_t,P)-M(\widehat\lambda_v;A_t,P)}{M(\widehat\lambda_t;A_t,P)}\revision{.}
\end{equation}
A smaller $\mathcal L$ indicates a smaller loss in test performance when hyperparameters are selected on the validation set. The hyperparameter setting $\widehat\lambda_t$ is used only as a reference for calculating the Loss Ratio and plays no role in hyperparameter selection. Normalizing the performance loss by the best achievable test performance facilitates comparisons across algorithms and datasets with different absolute performance levels.

\subsection{Results}

This study first examines how closely different link prediction algorithms approach their best test performance across candidate hyperparameters when hyperparameters are selected on the validation set. To reduce the dependence of the results on specific sampling ratios and strategies, we calculate the mean Loss Ratio of each algorithm on each network across four sampling ratios ($\rho\in\{0.2,0.3,0.4,0.5\}$), 49 combinations of sampling strategies, and repeated trials. For each network, the Loss Ratios are then averaged separately across the six heuristic algorithms and the three learning-based algorithms.

\begin{figure}[t]
\centering
\includegraphics[width=0.8\textwidth]{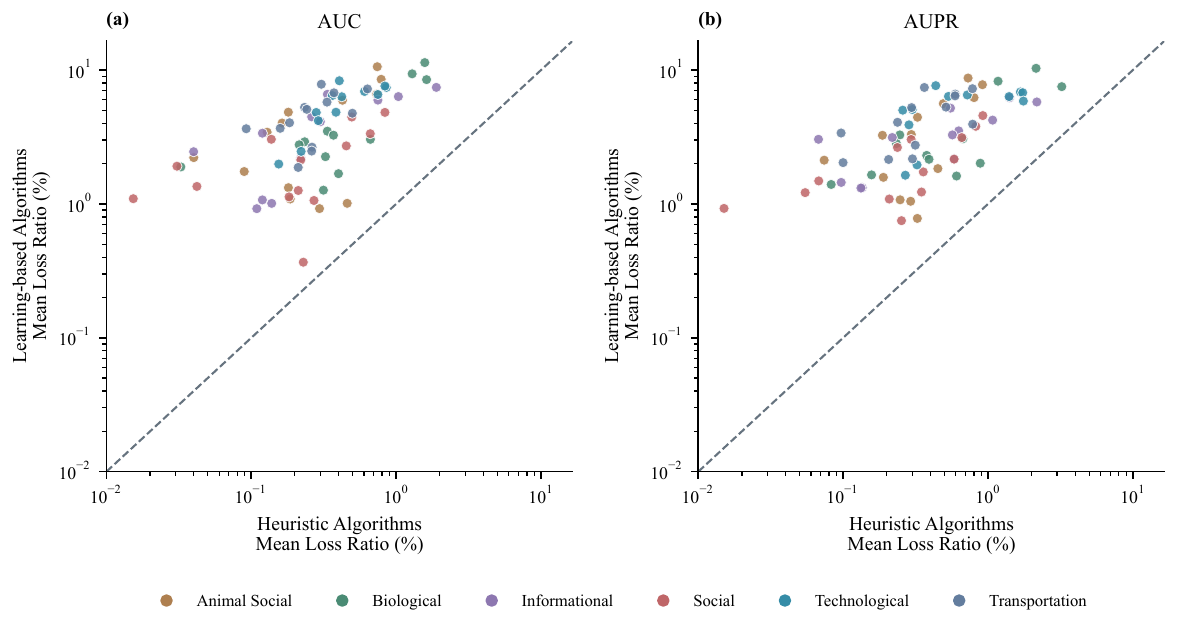}
\caption{Comparison of mean Loss Ratio between heuristic and learning-based algorithms across 75 real-world networks. (a) AUC; (b) AUPR. Each point represents one network\revision{. Results are averaged over $\rho\in\{0.2,0.3,0.4,0.5\}$.}}
\label{figure1}
\end{figure}

Figure~\ref{figure1} compares the two classes of algorithms across 75 networks. Each point represents the mean Loss Ratio of each class on a single network. For both AUC and AUPR, all points lie above the diagonal representing equal Loss Ratios, indicating that learning-based algorithms have a higher mean Loss Ratio than heuristic algorithms on every network. When all networks are weighted equally, the mean Loss Ratios of learning-based and heuristic algorithms are 4.107\% and 0.403\% for AUC, and 3.807\% and 0.572\% for AUPR, respectively. The mean Loss Ratio of learning-based algorithms is 10.2 times that of heuristic algorithms for AUC and 6.7 times for AUPR. \revision{Table~\ref{tab:network_weighted_lr} reports} the average results for each of the nine algorithms across the 75 networks. For AUC, all six heuristic algorithms have a mean Loss Ratio below 1\%, whereas the values for DeepWalk, GCN, and VGNAE are 5.350\%, 4.188\%, and 2.782\%, respectively. These results show that, within the range of candidate hyperparameters considered in this study, heuristic algorithms generally achieve test performance very close to their best performance across candidate hyperparameters when hyperparameters are selected on the validation set. In contrast, learning-based algorithms tend to exhibit larger gaps from their respective best performance.

\begin{table}[t]
\centering
\caption{Mean Loss Ratio (\%) of nine link prediction algorithms across 75 real-world networks. Results are averaged over $\rho\in\{0.2,0.3,0.4,0.5\}$.}
\label{tab:network_weighted_lr}

\renewcommand{\arraystretch}{1.15}

\begin{tabular*}{0.8\linewidth}{@{\extracolsep{\fill}}cccc@{}}
\toprule
Category & Algorithm & $\mathrm{LR}_{\mathrm{AUC}}$ & $\mathrm{LR}_{\mathrm{AUPR}}$ \\
\midrule

\multirow{6}{*}{Heuristic algorithms}
& RWR    & 0.143 & 0.203 \\
& LP     & 0.180 & 0.391 \\
& Katz   & 0.311 & 0.505 \\
& SRW    & 0.485 & 0.886 \\
& LHN-II & 0.420 & 0.374 \\
& LRW    & 0.882 & 1.071 \\

\addlinespace[6pt]
\midrule
\addlinespace[3pt]

\multirow{3}{*}{Learning-based algorithms}
& VGNAE    & 2.782 & 2.383 \\
& GCN      & 4.188 & 3.917 \\
& DeepWalk & 5.350 & 5.121 \\

\bottomrule
\end{tabular*}
\end{table}

\begin{table}[t]
\centering
\caption{Predictive performance of nine link prediction algorithms across 75 networks using hyperparameters selected on the validation set. AUC and AUPR are reported as mean $\pm$ standard deviation across network-level means, averaged over the four sampling ratios.}
\label{tab:overall_auc_ap}

\small
\renewcommand{\arraystretch}{1.15}

\begin{tabular*}{\linewidth}{@{\extracolsep{\fill}}cccc@{}}
\toprule
Category & Algorithm & AUC (Mean $\pm$ Std) & AUPR (Mean $\pm$ Std) \\
\midrule

\multirow{6}{*}{Heuristic algorithms}
& RWR      & $0.749 \pm 0.127$ & $0.769 \pm 0.120$ \\
& LP       & $0.735 \pm 0.143$ & $0.734 \pm 0.146$ \\
& Katz     & $0.742 \pm 0.125$ & $0.767 \pm 0.121$ \\
& SRW      & $0.740 \pm 0.145$ & $0.740 \pm 0.144$ \\
& LHN-II   & $0.723 \pm 0.111$ & $0.721 \pm 0.105$ \\
& LRW      & $0.742 \pm 0.143$ & $0.741 \pm 0.143$ \\

\addlinespace[6pt]
\midrule
\addlinespace[3pt]

\multirow{3}{*}{Learning-based algorithms}
& VGNAE    & $0.731 \pm 0.127$ & $0.756 \pm 0.121$ \\
& GCN      & $0.757 \pm 0.126$ & $0.779 \pm 0.121$ \\
& DeepWalk & $0.737 \pm 0.087$ & $0.735 \pm 0.085$ \\

\bottomrule
\end{tabular*}
\end{table}

Table~\ref{tab:overall_auc_ap} reports the means and standard deviations across the 75 networks of test AUC and AUPR for the nine algorithms using hyperparameters selected on the validation set. For each network, the results are first averaged over the four sampling ratios, 49 combinations of sampling strategies, and repeated trials. AUC and AUPR measure predictive performance, whereas the Loss Ratio measures the relative loss in test performance due to hyperparameter selection on the validation set, using the best test performance of the same algorithm across candidate hyperparameters as a reference. \revision{As shown in Table~\ref{tab:overall_auc_ap}}, a higher Loss Ratio does not necessarily imply lower predictive performance.

\begin{figure}[t]
\centering
\includegraphics[width=0.8\textwidth]{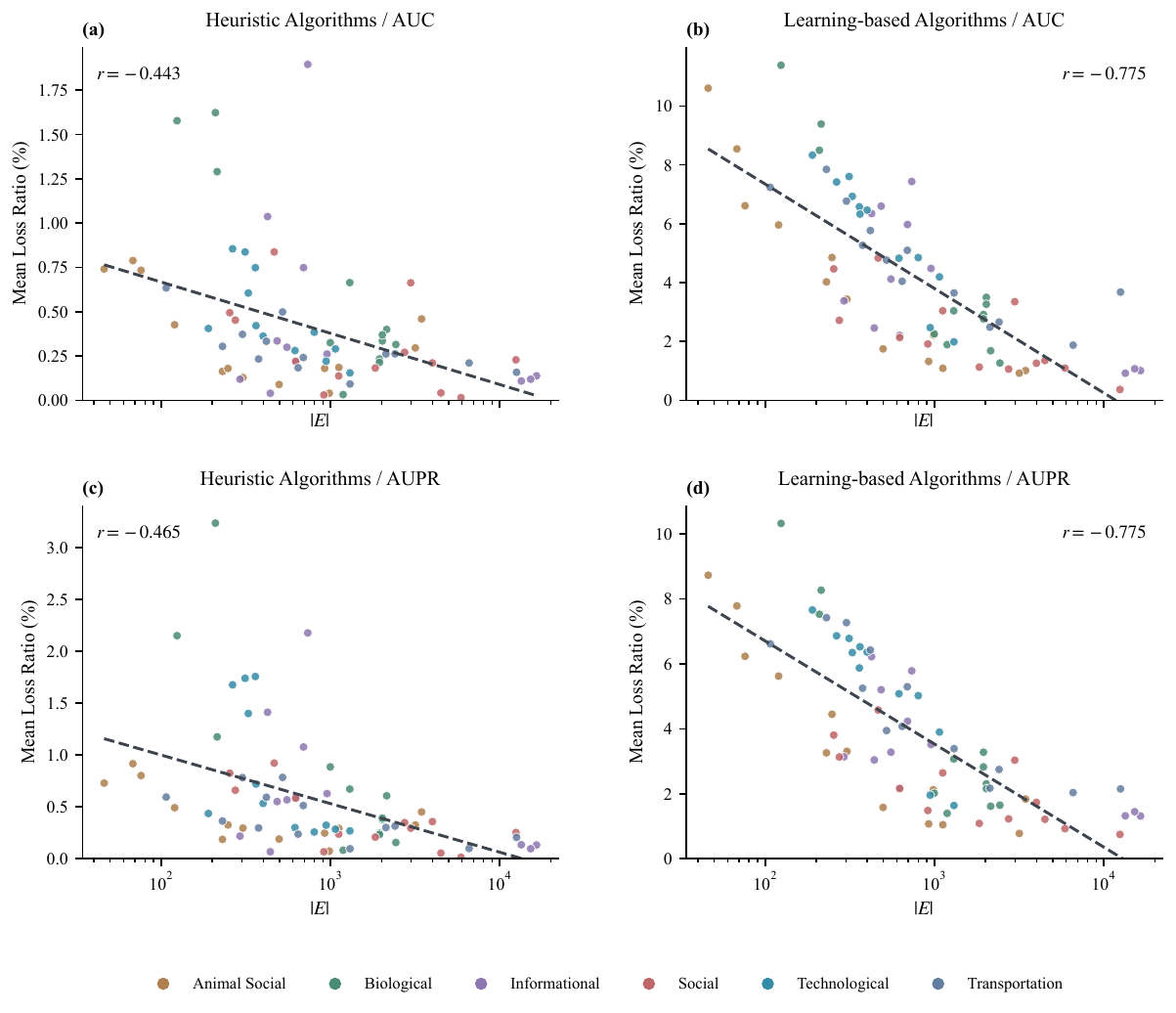}
\caption{Network size and mean Loss Ratio for the two algorithm categories. (a) AUC, heuristic algorithms; (b) AUC, learning-based algorithms; (c) AUPR, heuristic algorithms; (d) AUPR, learning-based algorithms. \revision{The horizontal axis shows the number of edges on a logarithmic scale}, and the vertical axis shows Loss Ratio (\%). Each point represents one network, colors indicate network types, and dashed lines indicate linear fits. Vertical scales differ across panels. Network size is measured on the largest connected component. Results are averaged over $\rho\in\{0.2,0.3,0.4,0.5\}$.}
\label{figure2}
\end{figure}

For both AUC and AUPR, Figure~\ref{figure2} shows how the mean Loss Ratios of the two classes of algorithms vary \revision{with network size, measured by the number of edges $|E|$ on a logarithmic scale.} The Loss Ratio generally decreases with network size for both classes, but the negative correlation is stronger for learning-based algorithms. For AUC, the Pearson correlation coefficients between the Loss Ratio and the logarithm of the number of edges are $-0.443$ for heuristic algorithms and $-0.775$ for learning-based algorithms. For AUPR, the corresponding coefficients are $-0.465$ and $-0.775$.

\begin{figure}[t]
\centering
\includegraphics[width=0.8\textwidth]{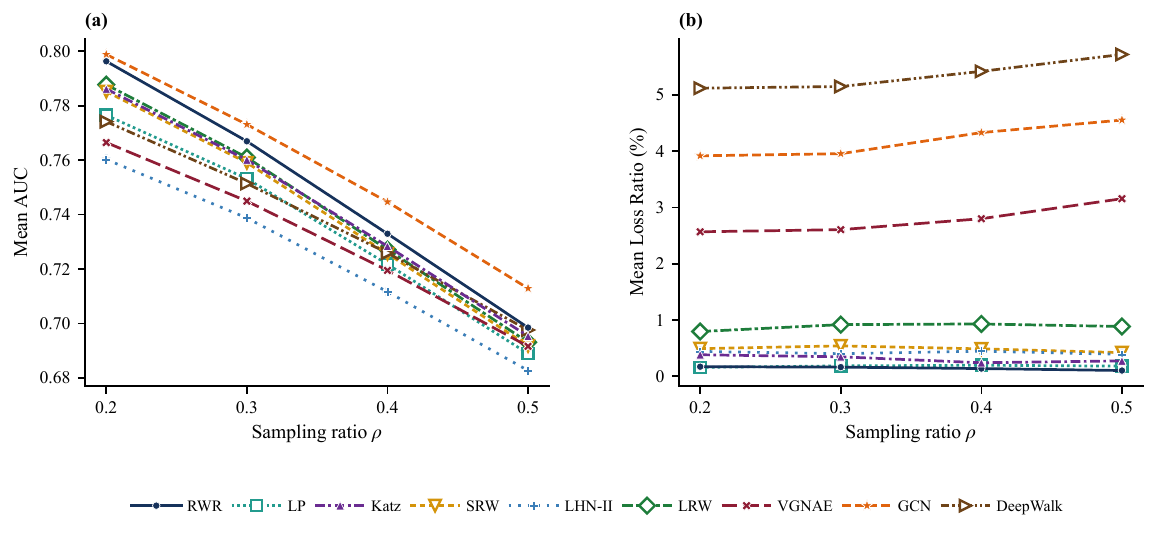}
\caption{Performance of nine link prediction algorithms across sampling ratios. (a) Mean AUC using validation-selected hyperparameters; (b) mean Loss Ratio (\%). Solid lines denote heuristic algorithms, and dashed lines denote learning-based algorithms.}
\label{figure3}
\end{figure}

To examine how the number of observed links affects predictive performance and the Loss Ratio, the nine algorithms are compared at different sampling ratios $\rho$ using the same set of networks. For each sampling ratio, the results of each algorithm on each network are first averaged over different combinations of sampling strategies and repeated trials. All networks are then weighted equally when calculating the overall mean. \revision{As shown in Figure~\ref{figure3}(a)}, the mean AUC obtained with hyperparameters selected on the validation set gradually decreases for all nine algorithms as $\rho$ increases. This indicates that the predictive performance of all methods is affected when fewer links are available in the training network. The Loss Ratio, however, exhibits different trends across algorithms, as shown in Figure~\ref{figure3}(b). All six heuristic algorithms maintain low Loss Ratios with relatively little variation across sampling ratios. In contrast, the Loss Ratios of DeepWalk, GCN, and VGNAE gradually increase with $\rho$. GCN achieves the highest mean AUC at all four sampling ratios, \revision{yet its Loss Ratio is considerably higher than those of the heuristic algorithms.} This again shows that higher predictive performance does not necessarily imply a \revision{smaller relative performance loss} due to hyperparameter selection on the validation set.

As $\rho$ increases, more links become available in the validation set, yet the relative gap between the test performance of learning-based algorithms and their best test performance across candidate hyperparameters continues to grow. This suggests that the effectiveness of hyperparameter selection cannot be explained by the size of the validation set alone. Unlike in conventional prediction tasks, observed links in link prediction provide data for training and evaluation and form the network structure used to compute prediction scores. Missing links therefore change both the number of available samples and the network structure used for prediction. Therefore, both the limited number of evaluation samples and the incomplete network structure affect prediction results.

\section{Theoretical Analysis}

To explain the differences in Loss Ratio between the two classes of link prediction algorithms, this section analyzes generalization error on partially observed networks and further examines how the complexity of the prediction function class and the sensitivity of algorithms to structural perturbations affect generalization.

\subsection{Problem Setting}

Consider a network with $N$ nodes. The true network is represented by an adjacency matrix $A^*\in\{0,1\}^{N\times N}$, which contains all true links and is what link prediction seeks to recover. In practice, $A^*$ cannot be directly observed, and only an observed graph $\hat A\in\{0,1\}^{N\times N}$ is available. A zero entry in $\hat A$ may indicate either the absence of a link in the true network or the presence of a true link that remains unobserved. Let $q\in(0,1)$ denote the observation ratio, which characterizes the sparsity of the observed graph. For an undirected network without self-loops, there are $N(N-1)/2$ possible node pairs. If $m$ node pairs are observed, then \revision{$q=2m/[N(N-1)]$}. A smaller $q$ indicates fewer observed node pairs and less information available in the observed graph.

Although the algorithm operates on the observed graph $\hat A$, its predictive ability is evaluated in terms of the expected risk on the true graph $A^*$. For any prediction model $h$, this expected risk is defined as
\begin{equation}
    R(h)=\mathbb{E}_{(i,j)\sim\mathcal D}
    \big[\ell(h(A^*)_{ij},A^*_{ij})\big],
\end{equation}
where $\ell(\cdot,\cdot)$ is the loss function for a node pair, $\mathcal D$ denotes the distribution over node pairs, and $(i,j)\sim\mathcal D$ denotes a node pair drawn from this distribution. Here, $h(A^*)_{ij}$ denotes the prediction score assigned by model $h$ to node pair $(i,j)$ given the true graph $A^*$, and $A^*_{ij}\in\{0,1\}$ indicates its true link status. Thus, $R(h)$ represents the expected loss of the model on the true network and serves as a theoretical benchmark for its predictive ability. Since the true graph $A^*$ is unobservable, $R(h)$ cannot be computed directly. In practice, the empirical risk is computed using the observed graph and the available training samples:
\begin{equation}
    \hat R_{\hat A}(h)=\frac{1}{m}\sum_{(i,j)\in\Omega_{\rm train}}
    \ell\big(h(\hat A)_{ij},A^*_{ij}\big),
\end{equation}
where $\Omega_{\rm train}$ denotes the set of node pairs used to compute the training loss, with $|\Omega_{\rm train}|=m$. The empirical risk $\hat R_{\hat A}(h)$ is the average loss over the training samples when the model takes the observed graph as input. The theoretical analysis focuses on the gap between the expected risk $R(h)$ on the true graph and the empirical risk $\hat R_{\hat A}(h)$ on the observed graph.

To examine how this gap varies across different types of algorithms, heuristic and learning-based methods are described within the same mathematical framework. Both types of algorithms can be viewed as families of parameterized prediction functions. Each function takes the adjacency matrix $\mathbf{A}$ as input and assigns a prediction score to each node pair, with higher scores indicating a greater likelihood of a link. The set of prediction functions obtained by varying the parameters over their admissible values defines the hypothesis space $\mathcal{H}$ of the algorithm. Each $h\in\mathcal{H}$ corresponds to a prediction function with a particular parameter setting. The hypothesis space characterizes the expressive capacity of an algorithm \revision{and may differ substantially across algorithms.} For example, the Katz index is parameterized by a single decay factor, resulting in a one-dimensional hypothesis space. In contrast, the prediction function of a GNN is determined by the weight matrices across its layers. The number of parameters is often several orders of magnitude larger, resulting in a high-dimensional hypothesis space. These differences in parameterization and functional form give rise to differences in the complexity and bias terms discussed below.

\subsection{Generalization Error}

Under the above problem setting, this section derives an upper bound on the gap between the expected risk $R(h)$ and the empirical risk $\hat R_{\hat A}(h)$, revealing how generalization error is affected by hypothesis space complexity, finite-sample effects, and the quality of the observed graph.

The first step is to specify how the true network is generated. Edges in graph data are not generated independently, which poses a fundamental challenge for theoretical analysis. To obtain a tractable probabilistic structure while preserving model expressiveness, this study adopts a latent space model~\cite{Sarkar_2011} to describe network generation. Latent space models are widely used in the theoretical analysis of link prediction, and numerous studies have examined the properties of link prediction algorithms within this framework~\cite{Sarkar_2011, Mao_2024, Hashimoto_2015, Chang_2025, Sebastian_2017, Zhou_2016, Benson_2019, Liu_2024}. In this model, the latent positions $z_i$ \revision{are} predefined parameters, and the network is generated \revision{conditional on} these positions.

Specifically, each node $i$ is associated with a latent feature vector $z_i \in \mathbb{R}^d$, where the dimension $d$ is fixed and typically much smaller than the number of nodes \revision{$N$}. The feature vectors of all nodes form a matrix $Z \in \mathbb{R}^{\revision{N} \times d}$. For undirected networks without self-loops, only node pairs satisfying $i < j$ are considered. Given $Z$, the probability of a link between the nodes in pair $(i,j)$ is
\begin{equation}
    \mathbb P(A^*_{ij}=1\mid Z)=g(z_i,z_j),
\end{equation}
where $g(\cdot,\cdot)$ is the link probability function. Common choices include a distance-based decay function $g(z_i, z_j) = \sigma(-\|z_i - z_j\|)$ and an inner-product function $g(z_i, z_j) = \sigma(z_i^\top z_j)$, where $\sigma$ is the sigmoid function. Intuitively, the distance or similarity between nodes in the latent space determines their \revision{connection probability.} An important assumption of the latent space model is conditional independence. Given $Z$, links between distinct unordered node pairs are generated independently, that is,
\begin{equation}
    A^*_{ij} \perp A^*_{kl} \mid Z, \qquad (i,j) \neq (k,l), \quad i < j, \ k < l.
\end{equation}
This conditional independence assumption provides the basis for the subsequent theoretical analysis.

To establish a meaningful generalization error bound under the above modeling framework, certain assumptions are imposed on the loss function and the model class. For any true label $y$, the loss for an individual node pair, $\ell(\cdot,y)$, is $L_\ell$-Lipschitz continuous, that is,
\begin{equation}
|\ell(x,y)-\ell(x',y)|\le L_\ell|x-x'|,
\end{equation}
and is bounded by $0\le \ell(x,y)\le B$. Here, $L_\ell$ is a constant determined by the loss function and its domain. The same $L_\ell$ can be used when different algorithms adopt the same loss function and domain. Lipschitz continuity limits the change in loss caused by changes in prediction scores, while boundedness restricts the range of loss values for individual samples.
A further assumption is that models in the hypothesis space $\mathcal H$ are stable under input perturbations. Specifically, for each model $h \in \mathcal{H}$, there exists a finite Lipschitz constant $L_h$ such that, for any admissible input matrix $X$ and its perturbed counterpart $X'$,
\begin{equation}
\|h(X)-h(X')\|_F \le L_h\cdot\|X-X'\|_2.
\end{equation}
Here, $L_h$ characterizes the sensitivity of model $h$ to structural perturbations, and different models may have different values of $L_h$. This assumption reflects a fundamental requirement for link prediction models. In practice, observed graphs often contain unavoidable noise, such as falsely reported edges, and the essential task of link prediction is to infer true network connections from incomplete and noisy observations. A suitable link prediction model must therefore be robust to such perturbations. Its prediction scores should not change dramatically when a small number of edges in the observed graph change. Conversely, a model that is overly sensitive to input perturbations may struggle to maintain stable predictive performance under slightly different observation conditions, even if it fits the training data well. \revision{Such a model is therefore unsuitable for link prediction.}

Under the above modeling framework and assumptions, the following generalization bound can be derived.
\begin{theorem}
Under the assumptions stated above, consider models in the hypothesis space $\mathcal H$. Let $m$ denote the number of training samples, with $m\approx qN(N-1)/2$, where $N$ is the number of nodes and $q$ is the observation ratio. For any $\delta\in(0,1)$, with probability at least $1-\delta$, the following inequality holds for all $h\in\mathcal H$:
\begin{equation}
\begin{aligned}
    R(h)-\hat R_{\hat A}(h) \le & 2L_\ell\mathfrak R_m(\mathcal H) +B\sqrt{\frac{\log(4/\delta)}{2m}}+\frac{L_\ell}{\sqrt m} L_h\cdot \|A^*-\hat A\|_2,
\end{aligned}
\end{equation}
\end{theorem}
The three terms reflect the fitting capacity of the hypothesis space, finite-sample uncertainty, and the effect of structural discrepancies between the observed and true graphs, respectively. A detailed proof is provided in Section~\ref{app:proof} of Materials and Methods.

The first term, $2L_\ell\mathfrak R_m(\mathcal H)$, depends on the Rademacher complexity of the hypothesis space. Intuitively, Rademacher complexity measures the fitting capacity of the hypothesis space. Formally, it examines how closely models within the hypothesis space can align their predictions with a set of random signs. A sufficiently flexible model can \revision{fit} these random signs even though they are unrelated to the underlying data. In contrast, models from a highly constrained hypothesis space have difficulty fitting such random noise. A higher Rademacher complexity therefore indicates a more complex hypothesis space and potentially weaker generalization ability. Specifically, given a sample of node pairs $S=(e_1,\ldots,e_m)$, where $e_i=(u_i,v_i)$, the empirical Rademacher complexity is defined as
\begin{equation}
\label{eq:rad_empirical}
    \widehat{\mathfrak R}_S(\mathcal H)
    =
    \mathbb E_{\boldsymbol{\sigma}} \left[  \sup_{h\in\mathcal H} \frac{1}{m}\sum_{i=1}^{m} \sigma_i h(A^*)_{e_i} \right],
\end{equation}
where $\sigma_1,\ldots,\sigma_m$ are independent Rademacher random variables that take values $+1$ or $-1$ with equal probability, and $h(A^*)_{e_i}$ denotes the prediction score assigned by model $h$ to node pair $e_i$. The idea behind this definition is to randomly assign a sign $\sigma_i$ to each sample and examine whether the hypothesis space contains a model whose prediction scores align closely with these random signs. The existence of such a model indicates that the hypothesis space has a strong fitting capacity and can \revision{fit} random noise. Conversely, if no model can closely match the random signs, the hypothesis space is relatively constrained. Taking the expectation over the training samples further yields the expected Rademacher complexity:
\begin{equation}
\label{eq:rad_expected}
    \mathfrak R_m(\mathcal H)
    =
    \mathbb E_{S\sim\mathcal D^m} \left[ \widehat{\mathfrak R}_S(\mathcal H) \right].
\end{equation}
\revision{Here, $\mathcal D^m$ denotes the $m$-fold product distribution of the node pair distribution $\mathcal D$, meaning that the sample $S$ consists of $m$ independent and identically distributed node pairs.} The term $\mathfrak R_m(\mathcal H)$ in the theorem refers to this expected Rademacher complexity.

The second term in the upper bound, $B\sqrt{\log(4/\delta)/(2m)}$, reflects the statistical uncertainty arising from finite samples. With a limited number of training samples, the empirical risk can only approximate the true expected risk, and a discrepancy between the two is inevitable. This term characterizes the magnitude of the discrepancy. As the sample size $m$ increases, the empirical risk provides a more stable estimate of the true expected risk, and this term decreases accordingly. The parameter $\delta$ controls the confidence level of the bound. Ensuring that the bound holds with a higher probability requires more conservative error control. Therefore, this term increases as $\delta$ decreases. The constant $B$ comes from the boundedness of the loss function and restricts the range of loss values for individual samples. In the preceding experiments, all link prediction algorithms receive the same input graphs. This term therefore does not account for the performance differences between the two classes of link prediction algorithms.

The third term, $\frac{L_\ell}{\sqrt m}L_h\cdot\|A^*-\hat A\|_2$, captures the effect of structural incompleteness by accounting for the discrepancy between the input graph used by the model and the true graph. Specifically, $\|A^*-\hat A\|_2$ measures the discrepancy between the adjacency matrices of the true and observed graphs, while $L_h$ characterizes the sensitivity of the model to input perturbations. Together, they determine how strongly differences in the input graph may affect the model \revision{output. The} Lipschitz constant $L_\ell$ of the loss function further controls how these output changes affect the prediction loss. This is consistent with the intuition behind link prediction. In practice, only part of the true network is often observable. When a model makes predictions based on such an incomplete graph, the structural information it extracts inevitably differs from the true network structure. If the model is also sensitive to input perturbations, this discrepancy is more likely to be amplified and propagated to the prediction results. Conversely, this component of the error becomes smaller when the observed graph is closer to the true graph or when the model is \revision{less sensitive} to input changes. Since $m\approx qN(N-1)/2$, this term also depends on the observation ratio $q$ and network size $N$. This indicates that the observation ratio affects both the number of available samples and the contribution of structural discrepancies to generalization error.

The upper bound identifies two algorithm-specific factors: hypothesis space complexity and sensitivity to structural perturbations. The following analysis first compares the structural sensitivity of different algorithms through controlled edge removal experiments and \revision{then examines the complexity of their prediction functions}. These analyses provide further insight into how these properties relate to the Loss Ratio results presented earlier.

\subsection{Sensitivity to Structural Perturbations}

The theoretical analysis suggests that the effect of structural incompleteness on link prediction performance also depends on the sensitivity of algorithms to structural perturbations. A natural question is: how much do the predictions of different algorithms change when the same number of edges is removed from the same network? To answer this question, we \revision{select 35 networks of varying sizes, measured by the number of edges, from the six categories of real-world networks introduced earlier. Details of the selected networks and experimental settings are provided in Sections~\ref{app:network_details} and~\ref{app:evaluation_metrics} of Materials and Methods.} For each algorithm, prediction scores are first computed for a set of node pairs on the original observed network. A small number of edges are then randomly removed, and the scores for the same node pairs are recomputed on the perturbed network. Hyperparameters are kept fixed throughout the experiment, while learning-based models are retrained on the perturbed network. Comparing the predictions before and after perturbation reveals how different algorithms respond to changes in network structure.

To quantify this response, we define the empirical topological sensitivity as
\begin{equation}
S_{\mathrm{emp}}=
\frac{
\|s_\epsilon-s_0\|_2/(\|s_0\|_2+\eta)
}{
\|A_\epsilon-A_0\|_2/(\|A_0\|_2+\eta)
},
\end{equation}
where $A_0$ and $A_\epsilon$ are the adjacency matrices before and after perturbation, respectively, and $s_0$ and $s_\epsilon$ are the corresponding vectors of prediction scores for the same node pairs. The small constant $\eta$ prevents division by zero in the normalization terms. The notation $\|\cdot\|_2$ denotes the Euclidean norm for prediction score vectors and the spectral norm for adjacency matrices.

This measure can be interpreted by examining its numerator and denominator separately. The numerator, $\|s_\epsilon-s_0\|_2/(\|s_0\|_2+\eta)$, measures the relative change in prediction scores, while the denominator, $\|A_\epsilon-A_0\|_2/(\|A_0\|_2+\eta)$, measures the relative change in network structure. Their ratio \revision{measures the relative change in prediction scores per unit of relative structural change.} For example, ignoring the small constant $\eta$, a relative structural change of $10\%$ and a relative change in prediction scores of $30\%$ yield $S_{\mathrm{emp}}=3$. A larger $S_{\mathrm{emp}}$ therefore indicates a greater change in prediction scores relative to the magnitude of the structural perturbation. These relative changes are measured using matrix or vector norms, not directly by the proportion of edges removed.

\begin{figure}[t]
\centering
\includegraphics[width=0.8\textwidth]{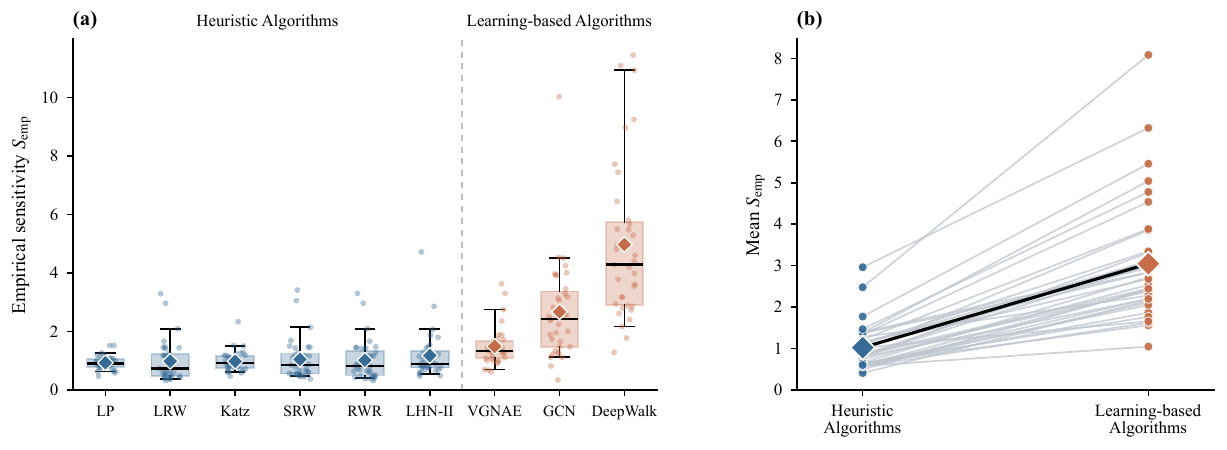}
\caption{Empirical topological sensitivity of \revision{the} nine link prediction algorithms \revision{across 35 networks}. (a) Sensitivity distributions for individual algorithms. (b) Paired comparison of the mean sensitivity of heuristic and learning-based algorithms on the same networks. \revision{Dots represent network-level results, diamonds indicate means across the 35 networks, gray lines connect paired results, and the black line connects the two diamonds in (b).}}
\label{figure4}
\end{figure}

Figure~\ref{figure4}(a) \revision{compares the empirical topological sensitivity of the nine algorithms across 35 networks.} Each point represents the sensitivity of an algorithm on a single network, \revision{averaged across perturbation ratios}. The box plots show the distributions across networks, and the diamonds indicate \revision{the mean sensitivity of each algorithm across the 35 networks}. The six heuristic algorithms generally exhibit low sensitivity, \revision{while all three learning-based algorithms exhibit higher mean sensitivity than the heuristic algorithms, with DeepWalk showing the highest sensitivity.}

Figure~\ref{figure4}(b) further compares the two classes of algorithms on the same networks. For each network, we calculate the mean sensitivity of the six heuristic algorithms and that of the three learning-based algorithms separately and connect the two values with a gray line. All \revision{35} gray lines rise from left to right, indicating that the mean sensitivity of learning-based algorithms \revision{exceeds that of heuristic algorithms} on every network examined. \revision{The diamonds represent the mean sensitivities of the two classes across the 35 networks, and the black line connects these two means.}

These results show that predictive \revision{accuracy} can \revision{change to substantially different degrees} across algorithms in response to structural perturbations of the same \revision{magnitude}. Heuristic algorithms compute prediction scores directly from structural information in the current network, such as paths and neighborhoods, whereas learning-based algorithms also learn node representations or model parameters from the network. Changes in network structure may therefore affect both the inputs to learning-based algorithms and the representations or parameters obtained through retraining. Missing links thus alter the information available to the algorithms and may affect their predictions to different degrees through different prediction processes. This provides a possible explanation for the differences in performance between the two classes of algorithms on partially observed networks.

\subsection{Prediction Function Complexity}

Another important factor identified by the theoretical analysis is the complexity of the prediction function class. Different hyperparameter settings can produce different prediction functions, and the complexity of the resulting function classes may vary across algorithms. We use empirical Rademacher complexity to compare these function classes across algorithms. Intuitively, this measure quantifies how closely the candidate prediction functions can align their scores with random signs assigned to the evaluation samples. A higher value indicates greater flexibility within the function class. To make prediction scores comparable across algorithms, the scores are first transformed into ranks, and the empirical Rademacher complexity of the finite set of candidate functions is then calculated. Details of the calculation are provided in Section~\ref{app:evaluation_metrics} of Materials and Methods.

\begin{figure}[t]
\centering
\includegraphics[width=0.8\textwidth]{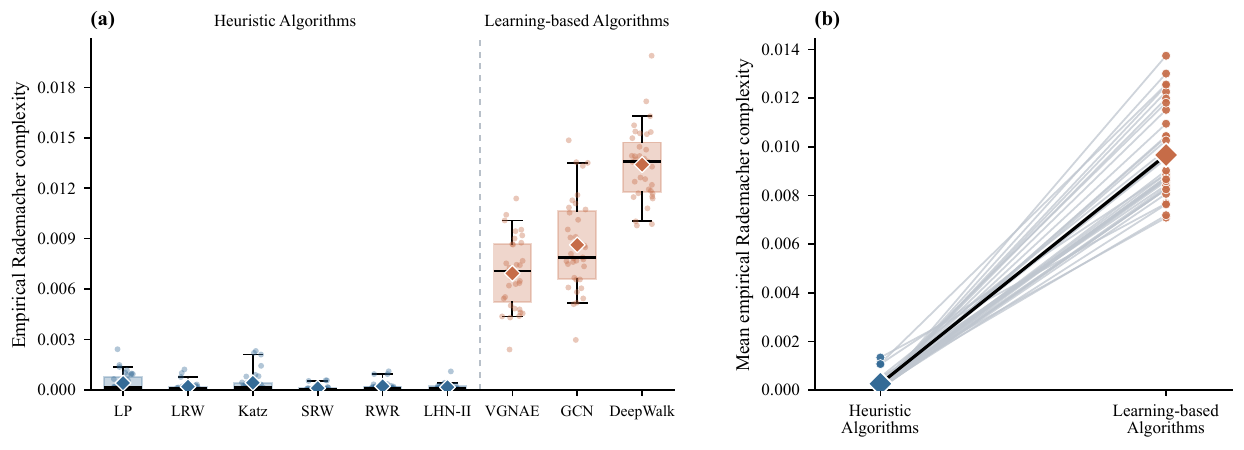}
\caption{Empirical Rademacher complexity of \revision{the nine link prediction algorithms across 35 networks.} \revision{(a) Complexity distributions for individual algorithms. (b) Paired comparison of the mean complexity of heuristic and learning-based algorithms on the same networks.} \revision{Dots represent network-level results, diamonds indicate means across the 35 networks, gray lines connect paired results, and the black line connects the two diamonds in (b).}}
\label{figure5}
\end{figure}

\revision{Figure~\ref{figure5}(a) compares the empirical Rademacher complexity of the nine algorithms across the 35 networks described above. The six heuristic algorithms generally have low empirical complexity, whereas all three learning-based algorithms show higher mean empirical complexity than the heuristic algorithms.}

\revision{Figure~\ref{figure5}(b) further compares the mean empirical complexity of the two classes of algorithms on the same networks. As in Figure~\ref{figure4}(b), all 35 gray lines rise from left to right, indicating that the mean empirical complexity of learning-based algorithms exceeds that of heuristic algorithms on every network examined.} The relative ordering of the two classes of algorithms remains unchanged when the sigmoid transformation is used as an alternative. These results indicate that, within the range of candidate hyperparameters considered in this study, learning-based algorithms \revision{produce function classes} with higher empirical complexity, consistent with the preceding theoretical analysis.

\section{Discussion}

In link prediction, hyperparameters must be selected based on the available observed network and validation data, without using test links to retrospectively identify the best settings. It is therefore worth examining separately the best predictive performance an algorithm can achieve across candidate hyperparameters and the actual performance achieved with hyperparameters selected on the validation set. This study uses the Loss Ratio to measure the relative difference between the two and finds that the mean Loss Ratio of learning-based algorithms exceeds that of heuristic algorithms on all 75 networks. However, this finding does not imply that learning-based algorithms have lower predictive accuracy. For example, GCN achieves the highest mean AUC at all four sampling ratios considered, yet its Loss Ratio remains higher than those of the heuristic algorithms. AUC, AUPR, and the Loss Ratio thus provide different information about algorithm performance. \revision{The first two} measure predictive accuracy, while the Loss Ratio reflects how closely the test performance obtained with hyperparameters selected on the validation set approaches the best test performance across candidate hyperparameters.

Several factors may influence the generalization performance of different algorithms. For example, an algorithm's sensitivity to hyperparameter changes affects the performance loss resulting from suboptimal hyperparameter selection. The complexity of the prediction function class and the algorithm's \revision{sensitivity to structural perturbations may also influence} its ability to generalize when network information is limited. \revision{Heuristic and learning-based algorithms use network information in different ways.} Heuristic algorithms typically compute prediction scores according to predefined topological rules, whereas learning-based algorithms also learn node representations or model parameters from the observed network. The latter offer greater flexibility but may also have more complex function classes and greater sensitivity to structural changes. \revision{The experimental results show that despite their greater expressive capacity, learning-based algorithms have considerably weaker generalization ability than heuristic algorithms when network information is limited.}

This study shows that predictive accuracy alone is insufficient to fully evaluate the practical performance of link prediction algorithms. For algorithms with many tunable parameters or greater expressive capacity, selecting appropriate hyperparameters when network information is limited also deserves attention. \revision{Previous studies have found that complex machine learning algorithms do not always outperform simple heuristic algorithms in link prediction tasks~\cite{Mara_2020,Muscoloni_2023,Menand_2024}}. Our findings offer a new perspective on this phenomenon. Future research on link prediction algorithms should therefore seek to improve model expressiveness and predictive accuracy while also reducing dependence on specific network observation conditions and improving the reliability of hyperparameter selection when network information is limited.

\section{Materials and Methods}

\subsection{Data}\label{app:network_details}
This study uses 75 networks from six categories: animal social, biological, information, social, technological, and transportation networks. Since this study primarily examines hyperparameter selection performance in link prediction algorithms and its relationship with network observation conditions, we emphasize diversity in network size and topology instead of considering application domains alone.

We retain the largest connected component of each network. The resulting networks contain between 27 and 6,474 nodes and between 46 and 16,494 edges, with both quantities spanning more than two orders of magnitude. Network density ranges from 0.00054 to 0.54583. The networks also differ substantially in degree heterogeneity and degree assortativity. This diversity in network size, sparsity, and connectivity allows us to compare the hyperparameter selection performance of different link prediction algorithms under a wide range of structural conditions. Table~\ref{tab:network_details} lists the name, node and edge counts, average degree, and density of each network.

\revision{We use the same 35 networks for the structural perturbation and empirical Rademacher complexity experiments. Networks of varying sizes, measured by the number of edges, are selected from each category: five biological networks and six networks from each of the remaining five categories. The selected networks are marked with asterisks in Table~\ref{tab:network_details}.}

\subsection{Link Prediction Algorithms}\label{app:algorithm_details}

This section describes how the nine link prediction algorithms compute prediction scores and specifies their candidate hyperparameter settings. Heuristic algorithms compute prediction scores for node pairs directly from the adjacency matrix of the observed network, whereas learning-based algorithms first learn node representations from the observed network and then compute scores based on these representations.

\subsubsection{Heuristic Algorithms}

Let $A$ denote the adjacency matrix of the observed network, $D=\operatorname{diag}(k_1,\ldots,k_N)$ the degree matrix, $I$ the identity matrix, and $F$ the prediction score matrix. The six heuristic algorithms are formulated as follows.

\paragraph{Local Path (LP).}
LP incorporates information from paths of length three in addition to paths of length two corresponding to common neighbors~\cite{Zhou_2009,Lu_2009}:
\begin{equation}
F=A^2+\lambda A^3,
\end{equation}
where $\lambda$ controls the contribution of paths of length three to the prediction scores.

\paragraph{Katz.}
Katz sums the contributions of walks of different lengths, with their weights decreasing as the walk length increases~\cite{Katz_1953}:
\begin{equation}
F=(I-\lambda A)^{-1}-I,
\end{equation}
where $\lambda$ is the decay parameter and must satisfy the corresponding convergence condition.

\paragraph{Leicht--Holme--Newman II (LHN-II).}
LHN-II incorporates normalization by node degrees into the calculation of path-based similarity~\cite{Leicht_2006}:
\begin{equation}
F=2m\xi D^{-1}\left(I-\frac{\lambda}{\xi}A\right)^{-1}D^{-1},
\end{equation}
where $m$ is the number of edges in the observed network, $\xi$ is the largest eigenvalue of $A$, and $\lambda$ controls the contribution of paths.

\paragraph{Random Walk with Restart (RWR).}
Let $W_{\mathrm{rw}}=D^{-1}A$ denote the random walk transition matrix and $\mathbf e_x$ the unit vector corresponding to node $x$. For each starting node, RWR computes a stationary visitation probability vector that incorporates a restart term returning the walk to its starting node~\cite{Tong_2006_RWR}:
\begin{equation}
\mathbf q_x=(1-\lambda)(I-\lambda W_{\mathrm{rw}}^\top)^{-1}\mathbf e_x.
\end{equation}
The final prediction score for nodes $x$ and $y$ is
\begin{equation}
F_{xy}=q_x(y)+q_y(x).
\end{equation}

\paragraph{Local Random Walk (LRW) and Superposed Random Walk (SRW).}
Both LRW and SRW use multi-step random walk visitation probabilities to compute node similarity~\cite{Liu_2010}. In their original formulations, the visitation probability vector for a random walk starting at node $x$ is initialized as $\boldsymbol\pi_x^{(0)}=\mathbf e_x$ and updated according to
\begin{equation}
\boldsymbol\pi_x^{(t+1)}=W_{\mathrm{rw}}^\top\boldsymbol\pi_x^{(t)}
\end{equation}
Let $q_x=k_x/(2m)$. The LRW similarity after $t$ steps and the SRW similarity accumulated over $\tau$ steps are given by
\begin{align}
F_{xy}^{\mathrm{LRW}}(t)
&=q_x\pi_x^{(t)}(y)+q_y\pi_y^{(t)}(x),\\
F_{xy}^{\mathrm{SRW}}(\tau)
&=\sum_{t=1}^{\tau}\left(q_x\pi_x^{(t)}(y)+q_y\pi_y^{(t)}(x)\right).
\end{align}

\onecolumn
\small
\setlength\tabcolsep{1.6pt}
\renewcommand\arraystretch{0.71}
\begin{longtable}{@{}>{\centering\arraybackslash}m{3cm}
                      >{\centering\arraybackslash}m{7cm}
                      >{\centering\arraybackslash}m{0.9cm}
                      >{\centering\arraybackslash}m{0.9cm}
                      >{\centering\arraybackslash}m{0.9cm}
                      >{\centering\arraybackslash}m{1.5cm}@{}}
  \caption{Structural statistics of the 75 networks after retaining the largest connected component. $N$ denotes the number of nodes, $|E|$ the number of links, $\langle k\rangle$ the average degree, and $r$ the network density. \revision{Networks marked with an asterisk are used in the topological sensitivity and empirical Rademacher complexity experiments.}\label{tab:network_details}}\\
  \toprule
  Domain & Name &$N$&$|E|$&$\langle k\rangle$&$r$\\
  \midrule
  \endfirsthead

  \toprule
  Domain & Name &$N$&$|E|$&$\langle k\rangle$&$r$\\
  \midrule
  \endhead

  \bottomrule
  \multicolumn{6}{@{}r}{}\\
  \endfoot

  \bottomrule
  \endlastfoot
  \multirow{13}{*}{Animal Social} & \detokenize{mammalia-voles-bhp-trapping-28}\revision{$^{*}$} & 27 & 46 & 3.41 & 0.1311 \\
   & \detokenize{reptilia-tortoise-network-fi-2008} & 38 & 68 & 3.58 & 0.0967 \\
   & \detokenize{mammalia-voles-plj-trapping-27}\revision{$^{*}$} & 35 & 76 & 4.34 & 0.1277 \\
   & \detokenize{mammalia-voles-bhp-trapping-23} & 59 & 120 & 4.07 & 0.0701 \\
   & \detokenize{mammalia-voles-bhp-trapping-22} & 105 & 230 & 4.38 & 0.0421 \\
   & \detokenize{reptilia-tortoise-network-fi-2011}\revision{$^{*}$} & 142 & 248 & 3.49 & 0.0248 \\
   & \detokenize{aves-weaver-social}\revision{$^{*}$} & 117 & 304 & 5.20 & 0.0448 \\
   & \detokenize{mammalia-voles-plj-trapping-25} & 160 & 497 & 6.21 & 0.0391 \\
   & \detokenize{mammalia-dolphin-floridatravel} & 157 & 924 & 11.77 & 0.0755 \\
   & \detokenize{reptilia-tortoise-network-fi} & 496 & 984 & 3.97 & 0.0080 \\
   & \detokenize{mammalia-dolphin-florida-forage}\revision{$^{*}$} & 176 & 1121 & 12.74 & 0.0728 \\
   & \detokenize{mammalia-dolphin-florida-overall} & 284 & 3171 & 22.33 & 0.0789 \\
   & \detokenize{insecta-ant-colony1-day11}\revision{$^{*}$} & 113 & 3454 & 61.13 & 0.5458 \\
  \midrule
  \multirow{12}{*}{Biological} & \detokenize{gene-fusion} & 110 & 124 & 2.25 & 0.0207 \\
   & \detokenize{maayan-pdzbase} & 161 & 209 & 2.60 & 0.0162 \\
   & \detokenize{bn-mouse-visual-cortex-2} & 193 & 214 & 2.22 & 0.0116 \\
   & \detokenize{bio-DM-LC}\revision{$^{*}$} & 483 & 997 & 4.13 & 0.0086 \\
   & \detokenize{bio-diseasome}\revision{$^{*}$} & 516 & 1188 & 4.60 & 0.0089 \\
   & \detokenize{bio-CE-LC} & 993 & 1300 & 2.62 & 0.0026 \\
   & \detokenize{bio-yeast} & 1458 & 1948 & 2.67 & 0.0018 \\
   & \detokenize{moreno_propro_propro} & 1458 & 1948 & 2.67 & 0.0018 \\
   & \detokenize{arenas-meta} & 453 & 2025 & 8.94 & 0.0198 \\
   & \detokenize{bio-celegans}\revision{$^{*}$} & 453 & 2025 & 8.94 & 0.0198 \\
   & \detokenize{Celegans-w}\revision{$^{*}$} & 297 & 2148 & 14.46 & 0.0489 \\
   & \detokenize{foodweb-little-rock}\revision{$^{*}$} & 183 & 2434 & 26.60 & 0.1462 \\
  \midrule
  \multirow{12}{*}{Informational} & \detokenize{DD-g107}\revision{$^{*}$} & 130 & 292 & 4.49 & 0.0348 \\
   & \detokenize{fs-adjnoun-adj-copperfield} & 112 & 425 & 7.59 & 0.0684 \\
   & \detokenize{polbooks}\revision{$^{*}$} & 105 & 441 & 8.40 & 0.0808 \\
   & \detokenize{webkb-texas-link1} & 269 & 484 & 3.60 & 0.0134 \\
   & \detokenize{webkb-wisconsin-link1}\revision{$^{*}$} & 280 & 553 & 3.95 & 0.0142 \\
   & \detokenize{email-enron-only} & 143 & 623 & 8.71 & 0.0614 \\
   & \detokenize{webkb-cornell-link1}\revision{$^{*}$} & 343 & 693 & 4.04 & 0.0118 \\
   & \detokenize{wiki_talk_ht} & 404 & 734 & 3.63 & 0.0090 \\
   & \detokenize{webkb-washington-link1} & 433 & 954 & 4.41 & 0.0102 \\
   & \detokenize{webkb-cornell-cocite}\revision{$^{*}$} & 346 & 13416 & 77.55 & 0.2248 \\
   & \detokenize{webkb-washington-cocite} & 434 & 15231 & 70.19 & 0.1621 \\
   & \detokenize{webkb-texas-cocite}\revision{$^{*}$} & 334 & 16494 & 98.77 & 0.2966 \\
  \midrule
  \multirow{13}{*}{Social} & \detokenize{moreno-lesmis}\revision{$^{*}$} & 77 & 254 & 6.60 & 0.0868 \\
   & \detokenize{moreno-highschool} & 70 & 274 & 7.83 & 0.1135 \\
   & \detokenize{moreno-innovation}\revision{$^{*}$} & 117 & 465 & 7.95 & 0.0685 \\
   & \detokenize{ia-enron-only} & 143 & 623 & 8.71 & 0.0614 \\
   & \detokenize{dimacs10-netscience}\revision{$^{*}$} & 379 & 914 & 4.82 & 0.0128 \\
   & \detokenize{librec-filmtrust-trust} & 610 & 1119 & 3.67 & 0.0060 \\
   & \detokenize{moreno_oz_oz}\revision{$^{*}$} & 217 & 1839 & 16.95 & 0.0785 \\
   & \detokenize{arenas-jazz} & 198 & 2742 & 27.70 & 0.1406 \\
   & \detokenize{ego-facebook} & 2888 & 2981 & 2.06 & 0.0007 \\
   & \detokenize{petster-hamster-household} & 874 & 4003 & 9.16 & 0.0105 \\
   & \detokenize{comp2012Net}\revision{$^{*}$} & 2097 & 4492 & 4.28 & 0.0020 \\
   & \detokenize{comp2014Net} & 2355 & 5904 & 5.01 & 0.0021 \\
   & \detokenize{petster-friendships-hamster-uniq}\revision{$^{*}$} & 1788 & 12476 & 13.96 & 0.0078 \\
  \midrule
  \multirow{12}{*}{Technological} & \detokenize{81-ISCAS89-s1208} & 131 & 190 & 2.90 & 0.0223 \\
   & \detokenize{83-ISCAS89-s1298}\revision{$^{*}$} & 156 & 264 & 3.38 & 0.0218 \\
   & \detokenize{86-ISCAS89-s1382} & 183 & 313 & 3.42 & 0.0188 \\
   & \detokenize{88-ISCAS89-s1400}\revision{$^{*}$} & 187 & 327 & 3.50 & 0.0188 \\
   & \detokenize{87-ISCAS89-s1386} & 185 & 360 & 3.89 & 0.0212 \\
   & \detokenize{91-ISCAS89-s1444}\revision{$^{*}$} & 210 & 363 & 3.46 & 0.0165 \\
   & \detokenize{89-ISCAS89-s1420} & 269 & 400 & 2.97 & 0.0111 \\
   & \detokenize{466-5728dc4b461efe0c7a675f37}\revision{$^{*}$} & 362 & 617 & 3.41 & 0.0094 \\
   & \detokenize{460-5728dc4b461efe0c7a675f3d} & 441 & 802 & 3.64 & 0.0083 \\
   & \detokenize{438-588f93d5a411221d0e7c6793}\revision{$^{*}$} & 398 & 943 & 4.74 & 0.0119 \\
   & \detokenize{77-ISCAS89-s1238} & 567 & 1070 & 3.77 & 0.0067 \\
   & \detokenize{434-58866954a411221d0e7c6781}\revision{$^{*}$} & 435 & 1303 & 5.99 & 0.0138 \\
  \midrule
  \multirow{13}{*}{Transportation} & \detokenize{contiguous-usa}\revision{$^{*}$} & 49 & 107 & 4.37 & 0.0910 \\
   & \detokenize{urban-brasilia} & 179 & 230 & 2.57 & 0.0144 \\
   & \detokenize{urban-washington} & 192 & 302 & 3.15 & 0.0165 \\
   & \detokenize{410-59488c124ed8f1bb6022a8df}\revision{$^{*}$} & 224 & 376 & 3.36 & 0.0151 \\
   & \detokenize{urban-new-york} & 248 & 418 & 3.37 & 0.0136 \\
   & \detokenize{convote}\revision{$^{*}$} & 219 & 521 & 4.76 & 0.0218 \\
   & \detokenize{411-59488c124ed8f1bb6022a8de}\revision{$^{*}$} & 397 & 644 & 3.24 & 0.0082 \\
   & \detokenize{urban-vienna} & 467 & 691 & 2.96 & 0.0064 \\
   & \detokenize{euroroad} & 1039 & 1305 & 2.51 & 0.0024 \\
   & \detokenize{inf-USAir97}\revision{$^{*}$} & 332 & 2126 & 12.81 & 0.0387 \\
   & \detokenize{ATC} & 1226 & 2408 & 3.93 & 0.0032 \\
   & \detokenize{opsahl-powergrid} & 4941 & 6594 & 2.67 & 0.0005 \\
   & \detokenize{as20000102}\revision{$^{*}$} & 6474 & 12572 & 3.88 & 0.0006 \\
  \midrule
\end{longtable}
\normalsize
\setlength{\tabcolsep}{6pt}
\renewcommand{\arraystretch}{1}

The above expressions describe the classical formulations of the two algorithms. The implementation retained for the main experiments uses three iterations, with $\lambda$ controlling the random walk updates. Specifically, let $B_0=I$, and
\begin{equation}
B_{t+1}=(1-\lambda)I+\lambda W_{\mathrm{rw}}^\top B_t,\qquad t=0,1,2.
\end{equation}
The prediction scores for LRW and SRW in the experiments are computed as
\begin{align}
F^{\mathrm{LRW}}&=B_3+B_3^\top,\\
F^{\mathrm{SRW}}&=\sum_{t=1}^{3}\left(B_t+B_t^\top\right)
\end{align}
Thus, for LRW and SRW, $\lambda$ denotes the iterative update coefficient, not the number of random walk steps $t$ or $\tau$ in the classical formulations.

\subsubsection{Learning-based Algorithms}

All three learning-based algorithms learn node embeddings from the observed network. Let $Z_{\mathrm{emb}}\in\mathbb R^{N\times d}$ denote the learned node representation matrix, whose $x$-th row corresponds to the representation $\mathbf z_x^{\mathrm{emb}}$ of node $x$. In our experimental implementation, all three algorithms compute the final prediction scores using the inner products of node representations:
\begin{equation}
F=Z_{\mathrm{emb}}Z_{\mathrm{emb}}^\top,\qquad F_{xy}=(\mathbf z_x^{\mathrm{emb}})^\top\mathbf z_y^{\mathrm{emb}}.
\end{equation}

\paragraph{DeepWalk.}
DeepWalk generates random walk sequences on the observed network and uses the Skip-gram model to learn node representations from these sequences~\cite{Perozzi_2014}. The number of random walks (walk number) and the walk length are considered candidate hyperparameters in this study.

\paragraph{GCN Graph Autoencoder.}
The GCN graph autoencoder uses a two-layer graph convolutional encoder to generate node representations $Z_{\mathrm{emb}}$ from the observed network and input node features~\cite{Kipf_2016_GAE}. The encoder is trained using a network reconstruction objective. The number of training epochs and the learning rate are considered candidate hyperparameters in the experiments.

\paragraph{Variational Graph Normalized Auto-Encoder (VGNAE).}
VGNAE incorporates variational inference into the graph autoencoder framework~\cite{Ahn_2021}. The encoder estimates the parameters of the latent distribution of node representations, from which node representations are sampled for network reconstruction. The training objective combines a network reconstruction term with a regularization term for the latent distribution. The number of training epochs and the learning rate are considered candidate hyperparameters in the experiments.

\subsection{Sampling Strategies}\label{app:sampling_details}

The test set sampling strategy $Q_t$ first samples test edges from the complete edge set. The validation set sampling strategy $Q_v$ then samples validation edges from the remaining edges. For a fixed $Q_t$, the test set and the target test environment remain unchanged, while varying $Q_v$ changes the validation environment. Under each sampling strategy, a specified number of edges is drawn without replacement. Table~\ref{tab:sampling_strategies} summarizes the weighting criteria and structural preferences of each sampling strategy. Details of the centrality measures involved can be found in ref.~\cite{Bi_centrality_2026}.

\begin{table}[ht]
\centering
\small
\caption{Link sampling strategies and their associated structural preferences.}
\label{tab:sampling_strategies}
\begin{tabular}{p{2.5cm}p{4cm}p{5cm}}
\toprule
Strategy & Weighting criterion & Structural preference \\
\midrule
Random & Uniform weights & All edges are sampled with equal probability \\
DegSum & $w_{ij}=k_i+k_j$ & Favors edges incident to high-degree nodes \\
DegMult & $w_{ij}=k_i k_j$ & Strongly favors edges joining two high-degree nodes \\
Betweenness & Edge betweenness centrality & Favors edges bridging different regions or communities \\
Closeness & Mean endpoint closeness centrality & Favors edges connecting more central nodes \\
PageRank & Mean endpoint PageRank & Favors edges joining nodes with higher global influence \\
Cluster & Mean endpoint local clustering coefficient & Favors edges in highly clustered regions \\
\bottomrule
\end{tabular}
\end{table}

\subsection{Evaluation Metrics}\label{app:evaluation_metrics}

This study uses the Area Under the Receiver Operating Characteristic Curve (AUC) and the Area Under the Precision--Recall Curve (AUPR) to evaluate link prediction performance. For a given validation or test set, let $n_+$ and $n_-$ denote the numbers of positive and negative samples among the node pairs used for evaluation, respectively. Let $s_i^+$ and $s_j^-$ denote the prediction scores of the $i$-th positive sample and the $j$-th negative sample, respectively. AUC is defined as
\begin{equation}
\mathrm{AUC}=\frac{1}{n_+n_-}
\sum_{i=1}^{n_+}\sum_{j=1}^{n_-}
\left[\mathbb{I}(s_i^+>s_j^-)
+\frac{1}{2}\mathbb{I}(s_i^+=s_j^-)\right],
\end{equation}
where $\mathbb{I}(\cdot)$ is the indicator function. This definition counts a positive sample receiving a higher score than a negative sample as $1$, and a tie as $1/2$.

AUPR is calculated from precision and recall as the prediction score threshold decreases. Let $k=1,\ldots,K$ index the thresholds corresponding to distinct prediction scores in descending order, and let $P_k$ and $R_k$ denote the precision and recall at the $k$-th threshold, respectively, with $R_0=0$. AUPR is then given by
\begin{equation}
\mathrm{AUPR}=\sum_{k=1}^{K}(R_k-R_{k-1})P_k.
\end{equation}
Here, precision and recall are defined as $P_k=\mathrm{TP}_k/(\mathrm{TP}_k+\mathrm{FP}_k)$ and $R_k=\mathrm{TP}_k/n_+$, respectively, where $\mathrm{TP}_k$ and $\mathrm{FP}_k$ denote the numbers of true positives and false positives at the corresponding threshold. Samples with identical prediction scores are processed at the same threshold.


\paragraph{Empirical Rademacher Complexity.}
To compare the complexity of the finite sets of prediction functions obtained from candidate hyperparameters across different algorithms, we fix the sampling ratio at $\rho=0.3$ and randomly remove a fraction $\rho$ of the edges while preserving network connectivity to construct the observed network $W$. Prediction scores are then computed for each candidate hyperparameter setting. The calibration and evaluation sets contain $m_c=512$ and $m=512$ node pairs, respectively. Each set consists of equal numbers of positive and negative samples, where positive samples are hidden true links from the original network and negative samples are nonedges in that network. When the number of samples in either class is insufficient to construct both sets, sampling with replacement is used, so duplicate samples or overlap between the two sets may occur. All algorithms use the same calibration and evaluation sets on a given network, with a base random seed of 42.

To reduce the influence of prediction score scales, let $c_1^\lambda,\ldots,c_{m_c}^\lambda$ denote the prediction scores on the calibration set for hyperparameter setting $\lambda\in\Lambda$, and let $s_i^\lambda$ denote the score of evaluation node pair $e_i$. A rank transformation based on the empirical distribution function of the calibration set is applied:
\begin{equation}
\tilde h_\lambda(W)_{e_i}=\frac{1}{2m_c}\sum_{j=1}^{m_c}\left[\mathbb I(c_j^\lambda<s_i^\lambda)+\mathbb I(c_j^\lambda\leq s_i^\lambda)\right].
\end{equation}
This transformation maps prediction scores to $[0,1]$ and uses midpoint ranks for tied scores. We generate $B_\sigma=500$ independent Rademacher random sign vectors $\boldsymbol\sigma^{(b)}$. Each vector and its negative are used, yielding a total of 1,000 sign vectors. The Monte Carlo estimate of the empirical Rademacher complexity of the finite set of candidate functions after rank transformation is given by
\begin{equation}
\begin{aligned}
\widehat{\mathfrak R}^{\mathrm{MC}}_S&=\frac{1}{2B_\sigma m}\sum_{b=1}^{B_\sigma}\bigg[\max_{\lambda\in\Lambda}\sum_{i=1}^m\sigma_i^{(b)}\tilde h_\lambda(W)_{e_i}\\
&+\max_{\lambda\in\Lambda}\sum_{i=1}^m(-\sigma_i^{(b)})\tilde h_\lambda(W)_{e_i}\bigg].
\end{aligned}
\end{equation}
As an alternative score transformation for comparison, the evaluation scores are standardized using the median and interquartile range of the calibration set and then transformed using the sigmoid function. If the interquartile range does not exceed $10^{-10}$, the standard deviation is used instead. If the standard deviation also does not exceed $10^{-10}$, a value of 1 is used. The standardized scores are clipped to $[-25,25]$. Both transformations estimate their parameters using only the calibration set. The complexity defined above characterizes the empirical complexity for a fixed observed network and a fixed set of candidate hyperparameters, rather than the expected complexity of the entire model hypothesis space.

\subsection{Mathematical Proofs}\label{app:proof}

\subsubsection{Mathematical Tools Used in the Proof}

We first state McDiarmid's inequality. Let $X_1,\ldots,X_m$ be independent random variables, and suppose that the function $f(X_1,\ldots,X_m)$ satisfies the bounded differences condition. That is, for any $i\in\{1,\ldots,m\}$, changing only the $i$-th variable yields
\begin{equation}
    \left| f(X_1,\ldots,X_i,\ldots,X_m) - f(X_1,\ldots,X_i',\ldots,X_m) \right| \le c_i.
\end{equation}
Then, for any $t>0$,
\begin{equation}
    \mathbb{P}\left( f-\mathbb{E}[f]\ge t \right) \le \exp\left( -\frac{2t^2}{\sum_{i=1}^{m}c_i^2} \right).
\end{equation}
This inequality is used to control the deviation of the empirical risk from its expectation.

The proof also uses Talagrand's contraction lemma. Let $\phi_i:\mathbb{R}\rightarrow\mathbb{R}$ be $L$-Lipschitz functions satisfying $\phi_i(0)=0$. For any set $\mathcal{V}\subseteq\mathbb{R}^m$,
\begin{equation}
    \mathbb{E}_{\sigma} \left[ \sup_{v\in\mathcal{V}} \sum_{i=1}^{m}\sigma_i\phi_i(v_i) \right] \le L\mathbb{E}_{\sigma} \left[ \sup_{v\in\mathcal{V}} \sum_{i=1}^{m}\sigma_i v_i \right],
\end{equation}

where $\sigma_1,\ldots,\sigma_m$ are independent Rademacher random variables, satisfying $\mathbb{P}(\sigma_i=1)= \mathbb{P}(\sigma_i=-1)=1/2$. The empirical Rademacher complexity $\widehat{\mathfrak R}_S(\mathcal H)$ and the expected Rademacher complexity $\mathfrak R_m(\mathcal H)$ used in the proof follow the definitions in Equations~\eqref{eq:rad_empirical} and~\eqref{eq:rad_expected}, respectively.

\subsubsection{Main Theorem and Its Proof}

Consider an undirected network without self-loops, with a true adjacency matrix $A^*\in\{0,1\}^{N\times N}$ and an observed adjacency matrix $\hat A\in\{0,1\}^{N\times N}$. Let
\begin{equation}
    \mathcal{E} = \{(i,j):1\le i<j\le N\}
\end{equation}
denote the set of all possible unordered node pairs. Assume that the training samples $S=(e_1,\ldots,e_m)$ are drawn independently from the same distribution $\mathcal{D}$, where $e_i\in\mathcal{E}$. Given the true graph $A^*$, the true label of node pair $e_i$ is $y_{e_i}=A^*_{e_i}$.

For any prediction function $h$ in the hypothesis space $\mathcal{H}$, the true risk is defined as
\begin{equation}
    R(h) = \mathbb{E}_{e\sim\mathcal{D}} \left[ \ell(h(A^*)_e,A^*_e) \right],
\end{equation}
and the empirical risk on the observed graph is defined as
\begin{equation}
    \hat R_{\hat A}(h) = \frac{1}{m}\sum_{i=1}^{m} \ell(h(\hat A)_{e_i},A^*_{e_i}).
\end{equation}
Similarly, the empirical risk on the true graph is defined as
\begin{equation}
    \hat R_{A^*}(h;S) = \frac{1}{m}\sum_{i=1}^{m} \ell(h(A^*)_{e_i},A^*_{e_i}).
\end{equation}

Assume that the loss function satisfies $0\le \ell(\cdot,y)\le B,$ and that, for any label $y$, $\ell(\cdot,y)$ is $L_\ell$-Lipschitz continuous with respect to the prediction score. Further assume that the model satisfies the operator stability condition
\begin{equation}
    \|h(X)-h(X')\|_F \le L_h\|X-X'\|_2,
\end{equation}
where $X$ and $X'$ are admissible input graph matrices.

\setcounter{theorem}{0}
\begin{theorem}
For any $\delta\in(0,1)$, with probability at least $1-\delta$, 
the following inequality holds for all $h\in\mathcal{H}$:
\begin{equation}
    \begin{aligned}
    R(h)-\hat R_{\hat A}(h) \le {}& 
    2L_\ell\mathfrak{R}_m(\mathcal{H}) 
    + B\sqrt{\frac{\log(4/\delta)}{2m}} \\
    &+ \frac{L_\ell}{\sqrt{q}N} L_h \|A^*-\hat A\|_2,
    \end{aligned}
\end{equation}
where $m\approx q N(N-1)/2$, and $q$ denotes the 
proportion of observed node pairs.
\end{theorem}

\begin{proof}
    We decompose the generalization error into two parts:
    \begin{equation}
        \begin{aligned}
        R(h)-\hat R_{\hat A}(h) = \left[ R(h)-\hat R_{A^*}(h;S)  \right] + \left[ \hat R_{A^*}(h;S)-\hat R_{\hat A}(h) \right].
        \end{aligned}
    \end{equation}

Consider the first term. Define
\begin{equation}
    \Phi(S) = \sup_{h\in\mathcal{H}} \left[ R(h)-\hat R_{A^*}(h;S) \right].
\end{equation}
Since the loss function satisfies $0\le\ell\le B$, changing a single node pair in the sample $S$ changes $\Phi(S)$ by at most $B/m$. Applying McDiarmid's inequality gives
\begin{equation}
    \mathbb{P} \left( \Phi(S)-\mathbb{E}_S[\Phi(S)]\ge t \right) \le \exp\left(-\frac{2mt^2}{B^2}\right).
\end{equation}
Setting $t=B\sqrt{\frac{\log(1/\delta)}{2m}}$, we obtain, with probability at least $1-\delta$,
\begin{equation}
    \Phi(S) \le \mathbb{E}_S[\Phi(S)] + B\sqrt{\frac{\log(1/\delta)}{2m}}.
\end{equation}

Next, introduce an auxiliary sample $S'=(e_1',\ldots,e_m')$, consisting of independent and identically distributed node pairs with $e_i'\sim\mathcal{D}$, where $S'$ is independent of $S$. By the definition of the true risk,
\begin{equation}
    R(h) = \mathbb{E}_{S'} \left[ \hat R_{A^*}(h;S') \right].
\end{equation}
Applying Jensen's inequality yields
\begin{equation}
    \begin{aligned}
    \mathbb{E}_S[\Phi(S)] &= \mathbb{E}_S  \left[ \sup_{h\in\mathcal{H}} \mathbb{E}_{S'} \left( \hat R_{A^*}(h;S') - \hat R_{A^*}(h;S) \right) \right] \\
    &\le \mathbb{E}_{S,S'} \left[ \sup_{h\in\mathcal{H}} \left( \hat R_{A^*}(h;S') - \hat R_{A^*}(h;S) \right) \right].
    \end{aligned}
\end{equation}

Since $S$ and $S'$ are independent and identically distributed, the two samples in each pair $(e_i,e_i')$ can be randomly exchanged without changing their joint distribution. Introducing independent Rademacher random variables $\sigma_1,\ldots,\sigma_m$ gives
\begin{equation}
    \begin{aligned}
    \mathbb{E}_S[\Phi(S)] \le \mathbb{E}_{S,S',\sigma} \left[ \sup_{h\in\mathcal{H}} \frac{1}{m}\sum_{i=1}^{m} \sigma_i \left( \ell(h(A^*)_{e_i'},y_{e_i'}) - \ell(h(A^*)_{e_i},y_{e_i}) \right) \right].
    \end{aligned}
\end{equation}
Using the subadditivity of the supremum, we separate the above expression into two terms. Since $S$ and $S'$ have the same distribution, we obtain
\begin{equation}
    \mathbb{E}_S[\Phi(S)] \le 2\mathfrak{R}_m(\ell\circ\mathcal{H}),
\end{equation}
where $\mathfrak{R}_m(\ell\circ\mathcal{H})$ denotes the expected Rademacher complexity of the loss function class.

To apply the contraction lemma, define for each sample
\begin{equation}
    \phi_i(t) = \ell(t,y_{e_i})-\ell(0,y_{e_i}).
\end{equation}
By the Lipschitz continuity of the loss function, each $\phi_i$ is $L_\ell$-Lipschitz and satisfies $\phi_i(0)=0$. Talagrand's contraction lemma therefore gives
\begin{equation}
    \mathfrak{R}_m(\ell\circ\mathcal{H}) \le L_\ell\mathfrak{R}_m(\mathcal{H}).
\end{equation}
It follows that
\begin{equation}
    \mathbb{E}_S[\Phi(S)] \le 2L_\ell\mathfrak{R}_m(\mathcal{H}).
\end{equation}
Substituting this result into the preceding probability bound and noting that $\log(1/\delta)\le\log(4/\delta)$, we obtain
\begin{equation}
    \begin{aligned} R(h)-\hat R_{A^*}(h;S) \le 2L_\ell\mathfrak{R}_m(\mathcal{H}) + B\sqrt{\frac{\log(4/\delta)}{2m}}
    \end{aligned}
\end{equation}
which holds for all $h\in\mathcal{H}$ with probability at least $1-\delta$.

Next, consider the second term. By the $L_\ell$-Lipschitz condition of the loss function,
\begin{equation}
    \hat R_{A^*}(h;S)-\hat R_{\hat A}(h)
    \le \frac{L_\ell}{m} \sum_{i=1}^{m} \left| h(A^*)_{e_i}-h(\hat A)_{e_i} \right|.
\end{equation}
By the Cauchy--Schwarz inequality,
\begin{equation}
    \begin{aligned}
    &\frac{1}{m}\sum_{i=1}^{m} \left| h(A^*)_{e_i}-h(\hat A)_{e_i} \right| \\
    &\le \frac{1}{\sqrt{m}} \left( \sum_{i=1}^{m} \left| h(A^*)_{e_i}-h(\hat A)_{e_i} \right|^2 \right)^{1/2} \\
    &\le \frac{1}{\sqrt{m}} \|h(A^*)-h(\hat A)\|_F.
    \end{aligned}
\end{equation}
Applying the operator stability condition of the model gives
\begin{equation}
    \begin{aligned}
    &\hat R_{A^*}(h;S)-\hat R_{\hat A}(h) \\
    &\le \frac{L_\ell}{\sqrt{m}} L_h \|A^*-\hat A\|_2.
    \end{aligned}
\end{equation}
Since $m\approx q N(N-1)/2$, the above bound can be expressed in terms of its order of magnitude by omitting constant factors:
\begin{equation}
    \hat R_{A^*}(h;S)-\hat R_{\hat A}(h) \le \frac{L_\ell}{\sqrt{q}N} L_h \|A^*-\hat A\|_2.
\end{equation}

Finally, combining the upper bounds for the two terms yields
\begin{equation}
    \begin{aligned}
    R(h)-\hat R_{\hat A}(h) \le & 2L_\ell\mathfrak{R}_m(\mathcal{H}) + B\sqrt{\frac{\log(4/\delta)}{2m}} \\
    &+ \frac{L_\ell}{\sqrt{q}N} L_h \|A^*-\hat A\|_2.
    \end{aligned}
\end{equation}
\end{proof}

\section*{Acknowledgments}
This work was supported by the National Natural Science Foundation of China under Grant No. T2293771, and the STI 2030-Major Project under Grant No. 2024ZD0523903.

\section*{Author Contributions}
T.Z.\ designed the research. X.J.\ and Z.D.\ refined the design. X.J.\ and Z.D.\ performed the research. X.J., Z.D., Y.L., Y.B.\ and T.Z.\ analyzed the data. X.J.\ and Z.D.\ wrote the manuscript. T.Z.\ edited the manuscript.

\section*{Competing Interests}
The authors declare no competing interests.

\end{document}